\documentclass[a4paper,conference]{IEEEtran}
\IEEEoverridecommandlockouts
\usepackage[acronym]{glossaries}
\newacronym{vr}{VR}{Virtual Reality}
\newacronym{xr}{XR}{eXtended Reality}
\newacronym{qoe}{QoE}{quality of experience}
\newacronym{qos}{QoS}{quality of service}
\newacronym{v2x}{V2X}{vehicle-to-everything}
\newacronym{uav}{UAV}{unmanned aerial vehicle}
\newacronym{faas}{FaaS}{Function-as-a-Service}
\newacronym{pubsub}{Pub/Sub}{Publish/Subscribe}
\newacronym{h3d}{H3D2}{holographic 3D}
\newacronym{ai}{AI}{artificial intelligence}
\newacronym{nbmp}{NBMP}{network-based media processing}
\newacronym{kpi}{KPI}{key performance indicator}
\newacronym{hc}{\emph{HoloCom}}{\emph{Holographic Communication}}
\newacronym{ml}{ML}{machine learning}
\newacronym{rem}{REM}{radio environment map}
\newacronym{drl}{DRL}{deep reinforcement learning}
\newacronym{sdr}{SDR}{software-defined radio}
\newacronym{mle}{MLE}{maximal likelihood estimate}
\newacronym{pdu}{PDU}{packet data unit}
\newacronym{per}{PER}{packet error rate}
\newacronym{fl}{FL}{federated learning}
\newacronym{fdrl}{FDRL}{federated deep reinforcement learning}
\newacronym{nwdaf}{NWDAF}{network data analytics function}
\newacronym{nef}{NEF}{network exposure function}
\newacronym{oam}{OAM}{operation, administration, and maintenance}
\newacronym{upf}{UPF}{user plane function}
\newacronym{csi}{CSI}{channel state information}
\newacronym{lstm}{LSTM}{long short-term memory}
\newacronym{gru}{GRU}{gated recurrent unit}
\newacronym{tdd}{TDD}{time-division duplex}
\newacronym{srs}{SRS}{sounding reference signal}
\newacronym{nlp}{NLP}{natural language processing}
\newacronym{mimo}{MIMO}{multi-input multi-output}
\newacronym{rnn}{RNN}{recurrent neural network}

\usepackage{subcaption}
\usepackage[
        bibstyle=ieee,
        citestyle=numeric-comp,
        maxcitenames=6,
        doi=false,
        eprint=false
    ]{biblatex}
\AtBeginBibliography{\footnotesize}

\DeclareFieldFormat{sentencecase}{#1}%
\AtEveryBibitem{%
  \clearfield{urlyear}%
  \clearlist{language}%
}

\newcommand{\preprintnote}[1]{%
\begin{refsection}%
   This is the accepted version of a work published at the \citefield{#1}{booktitle}. Please cite as: \fullcite{#1}.%
\end{refsection}%
}
\usepackage{amsmath,amssymb,amsfonts}
\usepackage{algorithmic}
\usepackage{graphicx}
\usepackage{textcomp}
\usepackage{xcolor}
\usepackage{cleveref}
\usepackage{flushend}%
\usepackage[range-phrase={\,--\,}, range-units=single, per-mode=symbol, binary-units, detect-all]{siunitx}

\def\BibTeX{{\rm B\kern-.05em{\sc i\kern-.025em b}\kern-.08em
    T\kern-.1667em\lower.7ex\hbox{E}\kern-.125emX}}
\begin{document}

\title{Evaluation of Transformer Empowered Channel Prediction for 5G and Beyond Communication \\
}

\IEEEpeerreviewmaketitle
\author{
\IEEEauthorblockN{
    Qiuheng Zhou\IEEEauthorrefmark{2},  Sergiy Melnyk\IEEEauthorrefmark{2}, Donglin Wang\IEEEauthorrefmark{2}, Hans D. Schotten\IEEEauthorrefmark{2}\IEEEauthorrefmark{1}
}
\IEEEauthorblockA{
    \IEEEauthorrefmark{2}German Research Center for Artiﬁcial Intelligence (DFKI), Germany \\
	Emails: \{qiuheng.zhou, sergiy.melnyk, hans.schotten$\}$@dfki.de
}
\IEEEauthorblockA{
    \IEEEauthorrefmark{1}Institute for Wireless Communication and Navigation, University of Kaiserslautern (RPTU), Germany\\
	\{dwang, schotten\}@rptu.de
 }

}

\maketitle

\let\thefootnote\relax\footnote{\preprintnote{zhou2024transformer}}

\begin{abstract}
Correctly predicting the channel is crucial for tackling the issue of channel aging in mobile communications, where channels change quickly over time. Current methods for predicting channels mostly rely on processing signals in sequence, meaning the channel for the upcoming frame is predicted one at a time. Consequently, as frames progress, the precision of these predictions tends to decline because errors tend to accumulate during the sequential prediction process. For preliminary research aimed at optimizing \gls{uav} communication channels by integrating intelligent channel predictor to the \gls{uav} communication system, this paper evaluates the performance of a channel predictor based on a Transformer mechanism in comparison with traditional serial data processing methods for Rayleigh fading channels in non-line-of-sight cellular communication scenarios. %
The study explores the effectiveness of machine learning models in predicting channel state Information. The Transformer model, recognized for its ability to handle sequential data and mitigate prediction error propagation, is analyzed for its computational efficiency and predictive accuracy against \gls{gru}-based and Kalman filter-based models. The study highlights the Transformer's superior performance in long-term prediction due to its attention mechanism, offering a promising approach for real-time communication applications.      
\end{abstract}

\glsresetall
\section{Introduction}
As the new generation of wireless communication approaches, there is a growing need for more efficient techniques to handle the significant expansion of intelligent devices and applications of the communication system \cite{QZ_9349624, QZ_9657177}. It is essential to address the inherent uncertainties and dynamic nature of the wireless environment and radio access network to meet the increasing requirements for performance and reliability in wireless communication systems.
The 5G standard \cite{QZ_3gpp2019study} specifies that in \gls{tdd} mode, each frame consists of several slots. The current \gls{csi} is determined in the frame's first slot using a predefined \gls{srs}. For the rest of the slots within the same frame, this initially estimated channel information from the first slot is used for designing precoding. In scenarios like the high-speed train and \gls{uav} communication, where the channel undergoes substantial aging, it is observed that key performance metrics such as the maximum achievable sum rate are adversely impacted. With the utilization of predicted \gls{csi}, it is possible to improve the performance of wireless communication \cite{ginige2024machine}. This integration of predictive analytics powered by \gls{ml} significantly enhances the overall efficiency and reliability of wireless communication systems. Traditional model-based approaches, such as autoregressive models \cite{QZ_truong2013effects}, depend on analytical models to describe the dynamic evolution of the channel. While methods like Kalman and Wiener Filter are effective when certain statistical properties of the channel are known and the channel behavior follows a predictable pattern with specific noise characteristics, they become increasingly complex and computationally intensive as bandwidth and the number of antennas increase. Additionally, their complexity rises with the volume of past channel data utilized. In contrast, neural networks like \gls{lstm} and \gls{gru} offer a more flexible alternative by learning directly from real data, making them more robust against disruptions and interference \cite{ QZ_8813020, QZ_9354041, QZ_9569310}. They approach channel prediction as a learning problem based on historical data, which aligns well with time series analysis.  Studies, such as those presented in \cite{QZ_8761308, QZ_9044427, QZ_kulkarni2019deepchannel}, have demonstrated the superiority of deep learning-based channel predictors over traditional Kalman Filter-based methods. These findings highlight the advantages of deep learning techniques in handling the intricacies and variability of modern wireless communication environments. To validate the efficacy of channel prediction methods using real communication data, an experimental setup was established based on \gls{sdr} for cellular communication and channel measurement \cite{ QZ_9860403, QZ_10012951}. The study confirmed the presence of prediction uncertainty due to the stochastic and non-stationary nature of signal propagation associated with mobility.

The above-mentioned neural network methods predict the next frame's channel using only past frame data. However, predicting channels for frames further into the future, such as the second next frame, requires both past channel data and predictions for the first future frame. This process is known as sequential channel prediction. Despite its prevalence in research, this approach has significant drawbacks: prediction errors tend to accumulate over time, becoming more pronounced with each additional predicted frame. This phenomenon, known as prediction error propagation, results in less accurate predictions and reduced data transmission rates, severely impacting the performance of neural network methods.

The Transformer model, equipped with a multi-head attention mechanism, introduced by Vaswani et al. \cite{QZ_vaswani2017attention}, has shown remarkable success across various fields, notably in natural language processing (NLP). Different from serial data processing of the conventional \gls{rnn}, which causes the prediction error propagation, the multi-head attention can perform parallel signal processing, avoiding any prediction error propagation. Thus, using the Transformer to build a channel prediction model deserves a try, which may possibly be integrated into a complex \gls{uav} communication system. %
In this paper, we compare a Transformer-based predictor against traditional methods for Rayleigh fading channels in None-Line-Of-Sight (NLOS) cellular scenarios using the 3GPP TDL-A model. The performance of different models is compared in detail.

The paper is organized as follows. A detailed system model and problem formulation are given in~\Cref{section2}. ~\Cref{section3} depicts the Transformer-based channel predictor with graphics and formulas. An Evaluation of Simulation Results in ~\Cref{section4} provides a comparative analysis of the Transformer model against other methods.  Finally, ~\Cref{section5} concludes this paper.

\section{problem formulation}\label{section2}
Generally, a frequency-flat fading \gls{mimo} system with $N_r$ receive and $N_t$ transmit antennas is given by: 
\begin{equation}\label{eq:1}
\begin{split}
&\mathbf{y}(t) = \mathbf{H}(t)\mathbf{x}(t) + \mathbf{z}(t) \\
\end{split}
\end{equation}
where $\mathbf{y}(t)$ represents $N_r$ received symbols at time $t$, $\mathbf{x}(t)$ are $N_t$ transmit symbols, $\mathbf{z}(t)$ is additive white Gaussian noise, $\mathbf{H}(t)= [h_{{n_r}{n_t}}(t)]_{{N_r}\times{N_t}}$ is the channel matrix at time $t$, and $h_{n_r n_t}\in\mathbb{C}^{1 \times 1}$ represents the complex-valued channel coefficient between transmit antenna $n_t$ and receive antenna $n_r$, where 1 $\leq n_r \leq N_r, \text{ and } 1 \leq n_t \leq N_t$. Due to delays in feedback and processing, $\mathbf{H}(t)$ does not equal $\mathbf{H}(t+\tau)$, with $\tau$ representing the delay. It is well-acknowledged that outdated \gls{csi} can significantly reduce the performance of communication systems. The objective of channel prediction is to forecast a future channel matrix, denoted as $\hat{\mathbf{H}}(t+\tau)$, that closely approximates the true future \gls{csi}, $\mathbf{H}(t+\tau)$, at the time $t+\tau$. 

\begin{figure}[!b]
    \centering
    \includegraphics[width=1\linewidth]{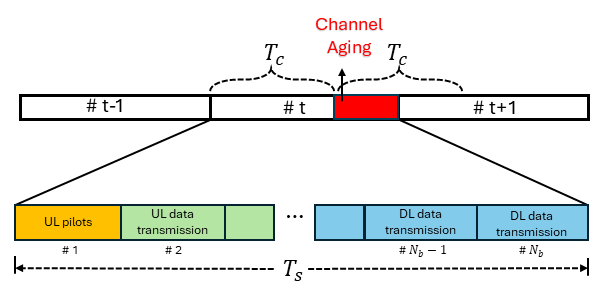}
    \caption{The 5G frame structure in the \gls{tdd} mode \cite{QZ_3gpp2019study}}
    \label{fig:tdd-frame}
\end{figure}

As shown in Fig.~\ref{fig:tdd-frame}, the frame structure in \gls{tdd} mode is often used in the 5G communication system. The time resource is divided into three phases, i.\,e., the channel estimation phase, the uplink data transmission phase, and the downlink data transmission phase. The uplink channel estimation phase is carried out in the first slot by acquiring the uplink pilot signals. The remaining slots are then assigned for uplink and downlink data transmissions. The $T_S$ is the period of the frame, which equals the \gls{srs} period. Since the time scale of each slot ranges from \SI{0.0625}{\milli\second} up to \SI{1}{\milli\second} according to different sub-carrier frequencies, it could be assumed that the channel remains time-invariant in each slot and changes from slot to slot. Note that the time-varying channel is mainly caused by the Doppler effect for wireless communication. The channel coherence time $T_c$ is defined as the duration over which the channel can be considered time-invariant and is inversely proportional to the frequency and user speed:    
\begin{equation}\label{eq:2}
\begin{split}
&T_c \approx \frac{0.5c}{vf} = \frac{0.5\lambda}{v}\\
\end{split}
\end{equation}
where $v$ is the moving speed of the user equipment and $f$ is the carrier frequency. When the $T_c$ is shorter than the frame period, channel aging occurs, leading to rapid channel variations due to user movement. This results in significant data transmission rate drops if initial slot channel estimations are relied on for subsequent slots. Baseband processing delays exacerbate this issue. Traditional methods, using sequential channel predictors, attempt to match fast time-varying channels but suffer from prediction error propagation and limited memory of past channel states. Unlike these methods, the channel prediction problem can be reformulated as a parallel channel mapping problem, which avoids these limitations. The historical channel estimates in the past $M$ frames can be adopted to predict the future channels in the next $N$ consecutive frames simultaneously, which can be formulated as:
\begin{equation}
\min_{\mathbf{\Theta}} \mathcal{L}(\mathbf{\Theta}) = \mathbb{E} \left[ \frac{\sum_{t=1}^{N} ||{\mathbf{H}}_{e}^{(T+t)} - \hat{\mathbf{H}}_{p}^{(T+t)}||^2}{\sum_{t=1}^{N} ||{\mathbf{H}}_{e}^{(T+t)}||^2} \right], \tag{3a}
\end{equation}

\begin{equation}
\text{s.t.} \quad (\hat{\mathbf{H}}_{p}^{(T+1)}, \ldots, \hat{\mathbf{H}}_{p}^{(T+N)}) = f_{\mathbf{\Theta}}(\hat{\mathbf{H}}_{e}^{(T-M+1)}, \ldots, \hat{\mathbf{H}}_{e}^{(T)}), \tag{3b}
\end{equation}
where $f_{\mathbf{\Theta}}(\cdot)$ is the parallel mapping model; $\mathbf{\Theta}$ is the set of model parameters; $\mathbf{H}_{e}^{(t)}$ is the actual effective channel at the first slot of the t-th frame; $\mathbf{H}_{p}^{(t)}$ is the predicted effective channel; $\hat{\mathbf{H}}_{e}^{(t)}$ is the estimated effective channel. The channel prediction aims to design the mapping model $f_{\mathbf{\Theta}}(\cdot)$. This matches perfectly with a transformer-based channel prediction scheme, which will be depicted in the next section.

\section{Transformer-based channel predictor}\label{section3}

\begin{figure}[!b]
    \centering
    \includegraphics[width=1\linewidth]{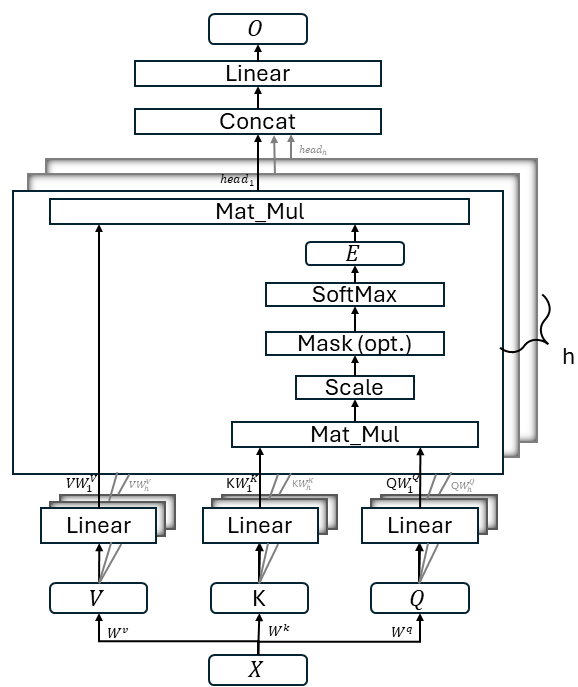}
    \caption{Multi-Head Attention consists of several parallel running attention layers, adapted from \cite{QZ_vaswani2017attention}}
    \label{fig:multihead}
\end{figure}

 The most advanced module of the transformer is called the multi-head attention mechanism  \cite{QZ_vaswani2017attention}, which is a neural network module that can perform parallel weighting functions. For channel prediction, the \gls{csi} from the historical frames can be adopted jointly to predict the channels for the next several future frames at once. Another advantage of the attention mechanism is that it can pay attention to the early input in a parallel manner, whereas, serial data processing forgets the early input easily. Since the Doppler effect dominates the channel fading, the channel itself has a long periodicity. The structure of the multi-head attention mechanism is shown in Fig.~\ref{fig:multihead}. By utilizing the attention mechanism, the input could produce a new representation of the feature considering the time sequence information. For a single-layer scaled dot-product attention, an attention function can be described as mapping a query and a set of key-value pairs to an output, where the query $\mathbf{Q}$, keys $\mathbf{K}$, values $\mathbf{V}$, and output $\mathbf{O_\mathrm{single}}$ are all vectors. The output $\mathbf{O_\mathrm{single}}$ is computed as a weighted sum of the values $\mathbf{V}$, where the weight assigned to each value $\mathbf{V}$ is computed by a compatibility function of the query $\mathbf{Q}$ with the Corresponding key $\mathbf{K}$. For a better illustration, for a given input $\mathbf{X}=[\mathbf{x}_1,\ldots,\mathbf{x}_n]\in\mathbb{R}^{m\times n}$, there are three different linear transformations as follows:
\begin{equation}
\mathbf{K} = {\mathbf{W}^k}\mathbf{X}, \tag{4a}
\end{equation}
\begin{equation}
\mathbf{Q} = {\mathbf{W}^q}\mathbf{X}, \tag{4b}
\end{equation}
\begin{equation}
\mathbf{V} = {\mathbf{W}^v}\mathbf{X}, \tag{4c}
\end{equation}
where $\mathbf{K}=[\mathbf{k}_1,\ldots,\mathbf{k}_n]\in\mathbb{R}^{d\times n}$, $\mathbf{Q}=[\mathbf{q}_1,\ldots,\mathbf{q}_n]\in\mathbb{R}^{d\times n}$, $\mathbf{V}=[\mathbf{v}_1,\ldots,\mathbf{v}_n]\in\mathbb{R}^{m\times n}$, where $d$ denotes the feature dimension of the key vector, $n$ denotes the length of the input historical channels, and $m$ denotes the feature dimension of each historical channel. $\mathbf{W}^k\in\mathbb{R}^{d\times m} $, $\mathbf{W}^q\in\mathbb{R}^{d\times m} $, and $\mathbf{W}^v\in\mathbb{R}^{m\times m} $ are the corresponding trainable linear transformation matrices. Based on $\mathbf{K}$ and $\mathbf{Q}$, the attention matrix $\mathbf{E}\in \mathbb{R}^{n\times n}$ can be denoted by
\begin{equation}
\mathbf{E} = \operatorname{Softmax}\left(\frac{\mathbf{K}^T \mathbf{Q}}{\sqrt{d}}\right), \tag{5} 
\end{equation}
The matrix of single layer output $\mathbf{O}_\mathrm{single}\in\mathbb{R}^{m\times n} $ is calculated as:
\begin{equation}
\mathbf{O}_\mathrm{single} = \operatorname{Attention}(\mathbf{Q},\mathbf{K},\mathbf{V})=\mathbf{V}\mathbf{E}, \tag{6} 
\end{equation}
It is found to be beneficial to linearly project the $\mathbf{K}$, $\mathbf{Q}$, and $\mathbf{V}$ $h$ times with different, learned linear projections to $d$, $d$, and $d_v$ dimensions, respectively. On each of these projected versions of
queries, keys, and values, the attention function is performed in parallel, yielding $d_v$-dimensional output values. These are concatenated and once again projected, resulting in the final values
\begin{equation}
\begin{aligned}
\mathrm{head}_i= \operatorname{Attention}(\mathbf{Q}{\mathbf{W}_i}^Q,\mathbf{K}{\mathbf{W}_i}^K,\mathbf{V}{\mathbf{W}_i}^V)\\
=\mathbf{V}{\mathbf{W}_i}^V\operatorname{Softmax}\left(\frac{(\mathbf{K}{\mathbf{W}_i}^K)^T \mathbf{Q}{\mathbf{W}_i}^Q}{\sqrt{d}}\right)
\end{aligned},\tag{7a}
\end{equation}

\begin{equation}
\mathbf{O}_\mathrm{multi} = \operatorname{Concat}(head_1,\dots,head_h)\mathbf{W}^O, \tag{7b}
\end{equation}
where the projections are parameter matrices $\mathbf{W}_i^Q\in\mathbb{R}^{{n}\times d}$, $\mathbf{W}_i^K\in\mathbb{R}^{{n}\times d}$, $\mathbf{W}_i^V\in\mathbb{R}^{{n}\times d_v}$, $\mathbf{W}^O\in\mathbb{R}^{hd_v\times d}$, and $\mathbf{O}_\mathrm{multi}\in\mathbb{R}^{{m}\times n}$. Due to the reduced dimension of each head, the total computational cost is similar to that of single-head attention with full dimension.

\begin{figure}[t]
    \centering
    \includegraphics[width=1\linewidth]{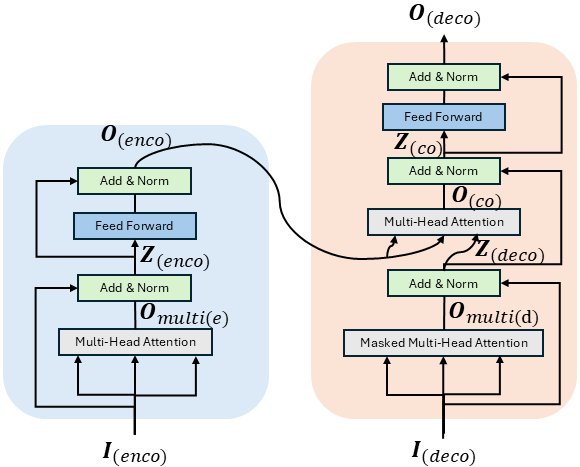}
    \caption{The structure of transformer-based channel prediction model, adapted from \cite{QZ_vaswani2017attention}}
    \label{fig:tranformer}
\end{figure}

The transformer-based channel prediction model is shown in Fig.~\ref{fig:tranformer}, using an encoder and a decoder to extract and refine the historical channel data as the channel features, and infer and form the future channels by utilizing and recalling the features. Besides the above-introduced multi-head attention mechanism, the masked multi-head attention mechanism is also utilized. For the encoder, the input dataset is the vectorized real and imaginary part of each estimated historical channel in the previous $M$ frames $\mathbf{I}_\mathrm{enco}= [\hat{\mathbf{h}}^{(T-M+1)}, \ldots, \hat{\mathbf{h}}^{(T)}]$, where $\hat{\mathbf{h}}(t) = \left[ \text{vec}(\Re\{\hat{\mathbf{H}}_e^{(t)}\})^T, \text{vec}(\Im\{\hat{\mathbf{H}}_e^{(t)}\})^T \right]^T
$. The matrices of key $\mathbf{K}_e$, query $\mathbf{Q}_e$, and value $\mathbf{V}_e$ in the encoder are calculated similarly to (4a)-(4c). Then the matrices of key, query, and value are linearly projected to $h$ subset of matrices for multi-head attention calculations. According to (7a) and (7b), the output of attention mechanism $\mathbf{O}_\mathrm{multi(e)}$ is calculated. To avoid the gradient vanishing problem, the residual connection and layer normalization are taken into consideration, so we have 
\begin{equation}
\mathbf{Z}_\mathrm{(enco)}= \text{Norm}(\mathbf{I}_\mathrm{(enco)}+\mathbf{O}_\mathrm{multi(e)}), \tag{8}
\end{equation}
where $\text{Norm}(\mathbf{X}) = \frac{\mathbf{X}[i,j] - \mu_j}{\sqrt{\delta_j^2 + \epsilon}}$ denotes the standard normalization operation with expectation $\mu_j$ and variance $\delta_j^2$ of the $\mathbf{X}[:,j]$. The constant $\epsilon$ is used to avoid an ill-conditioned problem. After that, a fully connected feed-forward network and an extra normalization network are used to further extract the features of the input dataset, which is given as:
\begin{equation}
\mathbf{O}_\mathrm{(enco)}= \text{Norm}(\mathbf{Z}_\mathrm{(enco)}+\text{FFN}(\mathbf{Z}_\mathrm{(enco)}), \tag{9}
\end{equation}
where the fully connected feed-forward network is written as:
\begin{equation}
\operatorname{FFN}(x) = \text{max}(0,xW_1+b_1)W_2+b_2, \tag{10}
\end{equation}

The output of the encoder would be input again into the decoder structure for accurately predicting the future channels in the next several frames. First, the input dataset of the encoder $\mathbf{I}_\mathrm{(enco)}= [\hat{\mathbf{h}}^{(T-M+1)}, \ldots, \hat{\mathbf{h}}^{(T-L+1)}, \ldots, \hat{\mathbf{h}}^{(T)}]$ would be cut starting from the $L$-th historical frame, combined with the initial $N$ steps
of future frames with zeros generated by zero padding, we can get the input dataset of the decoder $\mathbf{I}_\mathrm{(deco)}= [\hat{\mathbf{h}}^{(T-L+1)}, \ldots, \hat{\mathbf{h}}^{(T)}, \hat{\mathbf{h}}^{(T+1)}=\mathbf{0},\ldots, \hat{\mathbf{h}}^{(T+N)}=\mathbf{0}]$. Same as the encoder, the matrices of key $\mathbf{K}_d$, query $\mathbf{Q}_d$, and value $\mathbf{V}_d$ of the decoder are calculated, and then linearly projected. So, similar to (7a), considering the masked time-series information, the attention matrix of each layer of the multi-head mechanism could be calculated as:
\begin{equation}
\begin{aligned}
\mathrm{head}_i=\mathbf{V_d}{\mathbf{W}_i}^V\operatorname{Softmax}\left(\operatorname{Mask}(\frac{(\mathbf{K_d}{\mathbf{W}_i}^K)^T \mathbf{Q_d}{\mathbf{W}_i}^Q}{\sqrt{d}})\right)
\end{aligned},\tag{11}
\end{equation}
where the mask operation is used to avoid paying attention to the future channels, which could be written as:
\begin{equation}
\operatorname{Mask}(\mathbf{X})= \mathbf{X} + \mathbf{tril}(-\infty),   \tag{12}
\end{equation}
where $\mathbf{tril}(-\infty)$ denotes a lower triangular matrix with each lower triangular element being negative infinity. The masking operation is used to shield the effect caused by zero padding.
Then we get the output of the masked multi-head attention mechanism in the decoder according to (7b):
\begin{equation}
\begin{aligned}
\mathbf{O}_\mathrm{multi(d)} = \operatorname{Concat}(head_1,\dots,head_h)\mathbf{W}^O
\end{aligned},\tag{13}
\end{equation}
Similar to (8), the hidden variables of the decoder input could be obtained by
\begin{equation}
\mathbf{Z}_\mathrm{(deco)}=\operatorname{Norm}(\mathbf{I}_\mathrm{(deco)}+\mathbf{O}_\mathrm{multi(d)}),\tag{14}
\end{equation}
Moreover, the output of the encoder and the hidden variables of the decoder are converted to be matrices of key $\mathbf{K}$, query $\mathbf{Q}$, and value $\mathbf{V}$ for the additional multi-head attention calculation, which could be written as:
\begin{equation}
\begin{aligned}
\mathbf{Q} = \mathbf{W}^q\mathbf{Z}_\mathrm{(deco)},
\end{aligned}\tag{15a}
\end{equation}
\begin{equation}
\begin{aligned}
\mathbf{K} = \mathbf{W}^k\mathbf{O}_\mathrm{(enco)},
\end{aligned}\tag{15b}
\end{equation}
\begin{equation}
\begin{aligned}
\mathbf{V} = \mathbf{W}^v\mathbf{O}_\mathrm{(enco)},
\end{aligned}\tag{15c}
\end{equation}
Then we get the output of the second multi-head attention $\mathbf{O}_{(co)}$ in the decoder according to (7a)-(7b). Based on this step, each future channel could naturally correlate with channels in previous frames. Then, the output of the decoder could be obtained by
\begin{equation}
\mathbf{Z}_{(co)}=\operatorname{Norm}(\mathbf{Z}_\mathrm{(deco)}+\mathbf{O}_\mathrm{(co)}),\tag{16}
\end{equation}
\begin{equation}
\mathbf{O}_\mathrm{(deco)}=\operatorname{Norm}(\mathbf{Z}_\mathrm{(co)}+\operatorname{FFN}(\mathbf{Z}_\mathrm{(co)}),\tag{17}
\end{equation}
where $\mathbf{O}_\mathrm{(deco)}=[\hat{\mathbf{h}}_p^{(T-L+1)}, \ldots, \hat{\mathbf{h}}_p^{(T)}, \hat{\mathbf{h}}_p^{(T+1)},\ldots, \hat{\mathbf{h}}_p^{(T+N)}]$, from which we can get the predicted channel in the next N frames $\hat{\mathbf{H}}_p =[\hat{\mathbf{h}}_p^{(T+1)},\ldots, \hat{\mathbf{h}}_p^{(T+N)}]$.

\section{Evaluation of Simulation results}\label{section4}
In this section, the performance of the Transformer-based channel predictor is evaluated and compared with other serial data processing methods. To assess the algorithms, the Rayleigh fading channel in a non-line-of-sight cellular communication scenario is simulated using the 3GPP TDL-A model \cite{QZ_3gpp2020study}. We set two antennas on both the base station and UE to communicate at $2GHz$. The channel is distorted by additive Gaussian noise. The moving speed of UE is set to $20 km/h$. Based on the equation (2), the calculated channel coherence time ($T_c$) approximates $13.5ms$, offering a basis for temporal analysis in channel state predictions. The dataset for model training and validation comprises 9000 randomly selected samples, with an additional 1000 samples designated for testing, extracted from the simulated dataset of a singular subcarrier.

The computational complexity of the prevalent methods for processing time-series data has been extensively documented in the literature \cite{QZ_8761308,QZ_9044427,QZ_8813020}. The author of \cite{QZ_vaswani2017attention} provided a comprehensive comparison of these methods with the attention mechanism, offering insights into their relative efficiencies. In this study, we compare the performance of Transformer with \gls{gru}-based and Kalman filter-based predictors. Additionally, we employ a naive prediction model, which posits that future channel states mirror the most recent observed state, serving as a baseline of outdated estimation for comparison. It is crucial to note that both the naive and Kalman filter-based methods obviate the need for a training phase. Instead, the Kalman filter coefficients are determined based on the maximum Doppler shift and the sampling rate, as elucidated in \cite{QZ_8761308}. The accuracy of these prediction models is quantified using the MSE metric, defined as $\text{MSE} = \dfrac{1}{T} \sum_{t=1}^{T} \left| \hat{H}(t) - H(t) \right|^2$, where $\hat{H}(t)$ and $H(t)$ represent the predicted and actual channel states, respectively. For initializing the \gls{gru}-based model, weights and biases commence from random values, subsequently refined through the Adam optimization algorithm. The \gls{gru} model is characterized by 150 hidden states and employs the $\tanh()$ activation function. Drawing on prior research and the parameters listed in Table \ref{tab:1}, the \gls{gru} model's prediction time is empirically estimated at approximately $30\mu\text{s}$ per instance. In contrast, the Transformer model exhibits a prediction time of around $100\mu\text{s}$ per instance. These findings suggest that both models are viable for practical, real-time applications, reflecting a promising balance between computational efficiency and predictive accuracy.
\begin{table}[htbp]
\begin{center}
    \caption{Parameters of algorithms}
    \label{tab:1}
    \begin{tabular}{|c|c|}
    \hline
    Parameter                & Value                             \\ \hline
    Attention Heads          & 4                              \\ \hline
    \gls{gru} hidden states  & 150                            \\ \hline
    Initial Learning rate            & 0.00008                           \\ \hline
    Activation function      & tanh()                           \\ \hline
    Epochs                   & 200                                 \\ \hline
    Batch Size               & 32                                 \\ \hline
    Optimizer                & Adam                              \\ \hline
    Loss                     & MSE                               \\ \hline
    \end{tabular}
\end{center}
\end{table}

\begin{figure}[!b]
    \centering
    \includegraphics[width=1\linewidth]{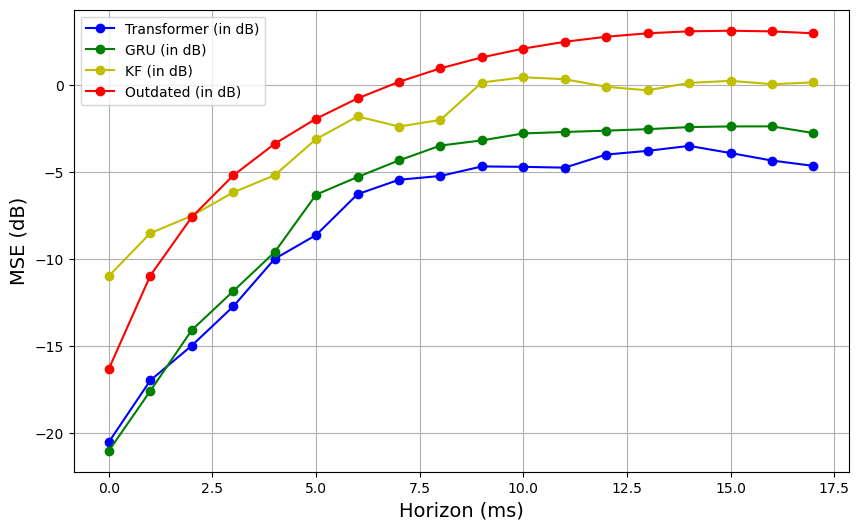}
    \caption{The performance comparison on channel prediction accuracy between prediction models for multiple prediction horizons using 5 historical channel observations.}
    \label{fig:performance}
\end{figure}

The comparative analysis of channel prediction models, namely the naive outdated model, Kalman filter-based model, \gls{gru}-based model, and Transformer-based model, is graphically represented in Fig.~\ref{fig:performance}. This analysis utilizes five historical observations of channel data to forecast future channel states across various temporal horizons. The empirical evidence distinctly demonstrates that models predicated on neural network architectures significantly surpass the predictive efficacy of traditional methodologies.

Upon scrutinizing the comparative predictive accuracies of the \gls{gru} and Transformer models within the initial 2ms horizon, it is discernible that the \gls{gru} model exhibits superior accuracy. Nevertheless, the augmentation of the prediction horizon precipitates a decline in temporal correlation, thereby escalating the complexity of accurate channel prediction. Under these conditions, the Transformer model manifests superior long-term predictive performance in comparison to the \gls{gru} model. Notably, an inflection point is observed at approximately $13 ms$, beyond which the error rates of neural network-based models plateau. This phenomenon delineates the channel's coherent time span, corroborating the findings presented in the preceding section.

\begin{figure}[!b]
    \centering
    \begin{subfigure}{0.48\textwidth}
        \centering
        \includegraphics[width=\textwidth]{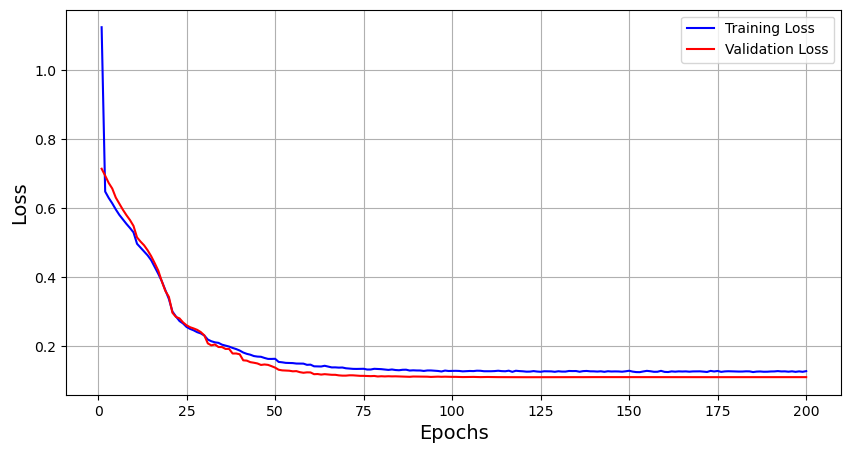}
        \caption{Training and Validation Loss Convergence of GRU}
        \label{fig:gru_loss}
    \end{subfigure}
    \hfill
    \begin{subfigure}{0.48\textwidth}
        \centering
        \includegraphics[width=\textwidth]{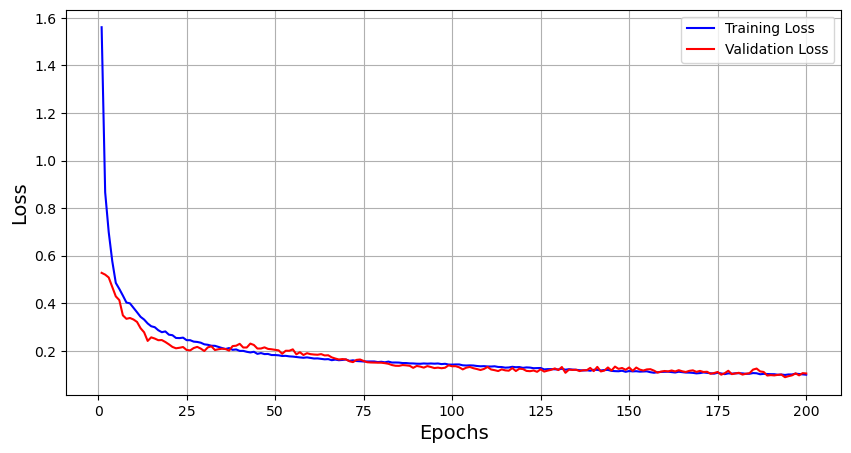}
        \caption{Training and Validation Loss Convergence of Transformer}
        \label{fig:transformer_loss}
    \end{subfigure}
    \caption{Training and Validation Loss Convergence of GRU and Transformer Models}
    \label{fig:loss_comparison}
\end{figure}

Fig.~\ref{fig:loss_comparison} presents the loss convergence plots for the \gls{gru} and Transformer models, respectively, over 200 epochs. The plots illustrate both the training and validation losses, providing insights into the models' learning behaviors and generalization capabilities. In Fig.~\ref{fig:gru_loss}, training and validation losses of \gls{gru} rapidly decrease from around $1.0$ to below $0.2$ within the first $50$ epochs. After this point, the losses stabilize with minor fluctuations, converging to approximately $0.15$, indicating effective learning and good generalization. Fig.~\ref{fig:transformer_loss} shows the loss convergence for the Transformer model. The training loss starts at around 1.5 and drops sharply to below 0.2 within the first 50 epochs. The validation loss follows a similar trend, starting slightly higher but quickly converging to the same value. Both models demonstrate effective learning and generalization, as evidenced by the rapid decrease in loss values during the initial epochs and the subsequent stabilization. The Transformer model starts with a higher initial loss compared to the \gls{gru} model but converges to a similar final loss value. This suggests that while the Transformer may require more initial adjustments during training, it achieves comparable performance to the GRU model in the long run.

\begin{figure}
    \centering
    \includegraphics[width=1\linewidth]{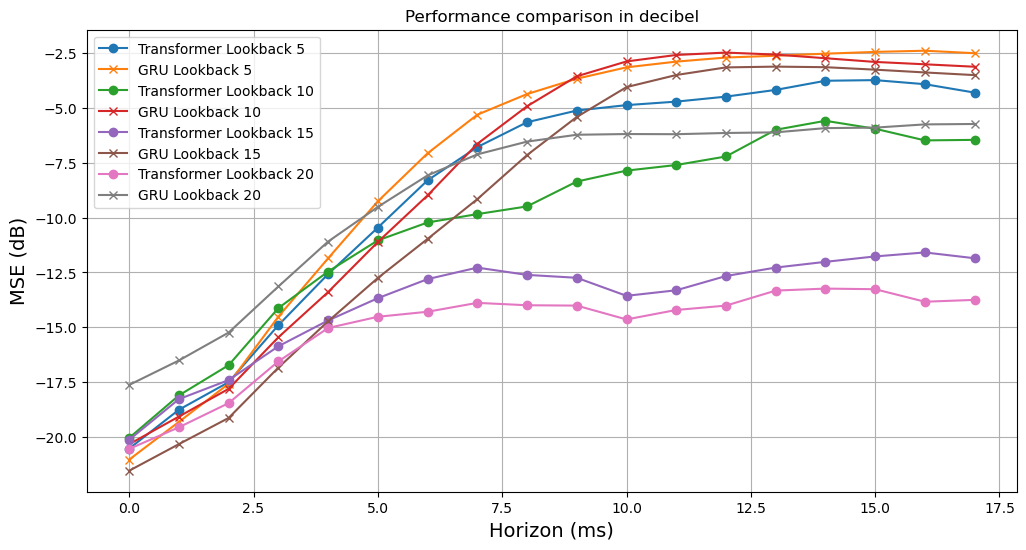}
    \caption{The performance comparison on channel prediction accuracy between the \gls{gru} and the Transformer using different steps of historical channel data for multiple prediction horizons.}
    \label{fig:transvsgru}
\end{figure}

Furthermore, this study conducted a comprehensive evaluation of the predictive capabilities of \gls{gru} and Transformer architectures by manipulating the quantity of historical channel data, herein defined as "Lookback", across diversified temporal horizons. The quantitative analysis, as delineated in Fig.~\ref{fig:transvsgru}, where we have taken 5, 10, 15, and 20 historical time steps for predicting the future channel states, reveals a positive correlation between the increment of Lookback intervals and the accuracy of channel prediction for both \gls{gru} and Transformer models. Notwithstanding, it is observed that the augmentation in Lookback intervals yields a marginal improvement in the performance metrics of the \gls{gru}-based model. Conversely, the Transformer model demonstrates a pronounced enhancement in predictive performance with an increase in Lookback intervals, attributable to its inherent proficiency in modeling long-term dependencies through the attention mechanism, significantly outperforming the capabilities of RNN-based methodologies, including \gls{gru}. 

It is imperative to note, that the benefits derived from extending Lookback intervals are subject to the constraints imposed by the temporal correlation inherent in the sampled dataset. Beyond a critical threshold, the extension of Lookback intervals ceases to contribute to performance enhancement. Specifically, in the context of our investigation as illustrated in Fig.~\ref{fig:transvsgru}, the performance metrics of the Transformer model exhibit negligible differences when comparing the utilization of 15 versus 20 Lookback steps, underscoring the existence of a plateau in performance gains attributable to extended Lookback intervals.

\section{Conclusion}\label{section5}
This paper presents a comprehensive analysis and comparison of Transformer-based models against conventional GRU-based and Kalman filter-based methods for channel prediction in non-line-of-sight cellular communication environments. Leveraging the 3GPP TDL-A model, the study demonstrated the Transformer model's enhanced capability to manage long-term dependencies and achieve superior predictive accuracy. The findings underscore the potential of integrating advanced neural network architectures into telecommunications systems to improve real-time communication performance. Since the TDL-A model may be relatively simple, future work could evaluate the algorithms using channel measurement data from complex \gls{uav} environments, and explore the optimization of these models for various communication scenarios, like massive \gls{uav} controlling and \gls{uav} assisted extended reality.

\section*{Acknowledgements}
This work of the authors was supported by the German Federal Ministry of Education and Research (BMBF) through the \emph{6G NeXt} project (Grant no. \emph{16KISK177K}).

\printbibliography

\end{document}